\documentclass{aa}

\usepackage{linenoaa}
\usepackage{siunitx}
\usepackage{booktabs}
\usepackage{tabularx}
\usepackage{array}
\usepackage{graphicx}
\usepackage{subfig}
\usepackage{afterpage}
\usepackage{amsmath}
\usepackage{upgreek}
\usepackage{txfonts}
\usepackage{hyperref}
\begin{document}

\title{Characterization of the anisotropic dust activity of interstellar comet 3I/ATLAS}

\author{Bin Liu\inst{1}\email{liub97@126.com}
        \and Xiaoping Zhang\inst{1}\corrauth{xpzhangnju@gmail.com}
        \and Xiaodong Liu\inst{2}\email{liuxd36@mail.sysu.edu.cn}
        \and Man-To Hui\inst{3}\email{manto@hawaii.edu}}

\institute{State Key Laboratory of Lunar and Planetary Sciences, Macau University of Science and Technology, Taipa, Macau 999078, People's Republic of China
\and School of Aeronautics and Astronautics, Shenzhen Campus of Sun Yat-sen University, Shenzhen, Guangdong 518107, People's Republic of China
\and Shanghai Astronomical Observatory, Chinese Academy of Sciences, No. 80 Nandan Road, Shanghai 200030, People's Republic of China}

\date{}

\abstract
{We constrained the activity geometry of the interstellar comet
	3I/ATLAS by combining high-resolution Hubble Space Telescope
	imaging with multi-epoch Zwicky Transient Facility observations
	and forward dust-dynamical modeling. The isotropic models explored here
	failed to reproduce the observed sunward structure, which was
	better matched by anisotropic emission from a rotating nucleus.
	Under the adopted prograde interpretation, the preferred
	solution has a high-obliquity spin state, with
	\(I\simeq85^\circ\) and \(\Phi\simeq15^\circ\), and an active
	source region concentrated at high southern latitudes,
	approximately between \(-90^\circ\) and \(-45^\circ\).
	The position-angle modulation of the narrow sunward jet
	provides an additional sky-plane constraint and is consistent
	with a near-polar source at \(\lambda_{\rm jet}\simeq-84^\circ\). The preferred model is consistent with sustained dust activity beginning in late January 2025 and the modeled dust-production rate increases from approximately $20\,\mathrm{kg\,s^{-1}}$ on 2025 July 21 to about $50\,\mathrm{kg\,s^{-1}}$ by 2025 August 21. The grain-size distribution evolves with time, with the maximum grain radius increasing from approximately 1 to 5 mm and the power-law index from about 3.3 to 3.6. The inferred spin geometry predicts a seasonal
	transition across perihelion. The southern source is favored
	during the inbound phase and becomes less illuminated as the
	subsolar latitude migrates northward. This provides a possible
	explanation for the pre-perihelion sunward jet and its
	subsequent weakening.}

\keywords{comets: individual: 3I/ATLAS -- comets: general -- interstellar objects -- methods: numerical}

\maketitle
\nolinenumbers

\section{Introduction} 
Interstellar objects provide rare direct samples of planetesimal
material formed outside the Solar System and subsequently
ejected into interstellar space. 3I/ATLAS is the third confirmed
interstellar object, after 1I/Oumuamua and 2I/Borisov, and its
strongly hyperbolic orbit establishes its interstellar origin
\citep{bolin2025interstellar,kareta2025near}.
Unlike 1I/Oumuamua, which showed no unambiguous coma,
3I/ATLAS displayed clear cometary activity at large heliocentric
distances. Prediscovery ZTF observations indicate dust activity
inward of at least \(r_{\rm H}\simeq6.5~{\rm au}\), with possible
sustained dust outflow beginning near \(r_{\rm H}\sim9~{\rm au}\),
while HST resolved an active dust coma at
\(r_{\rm H}=3.8~{\rm au}\)
\citep{ye2025prediscovery,jewitt2025hubble}.

Observations have shown that the activity of 3I/ATLAS is
strongly non-isotropic. HST resolved a broad sunward plume
near \(PA\simeq280^\circ\), together with a weaker antisolar
tail shaped by radiation pressure
\citep{bolin2025interstellar,jewitt2025hubble}.
Ground-based monitoring detected a faint jet whose position
angle (PA) varied periodically around the same direction,
suggesting a rotation period of order 15--17 hr
\citep{serra2025pre,santana2025temporal,hartman2026hatpi}.
More recent homogeneous optical monitoring independently
found a persistent sunward jet near \(PA\sim280^\circ\)
\citep{santana2026inbound}.
These observations motivate models with localized or
latitude-dependent source regions whose appearance is
affected by nucleus rotation and viewing geometry.

Recent dust-tail modeling over a broad pre- and post-perihelion
interval has further constrained the overall dust environment
of 3I/ATLAS \citep{moreno2026dust}. However, its rotational
state and active-region geometry remain difficult to determine
uniquely. The nucleus is embedded in a bright coma, so the
observed light curve can be dominated by dust scattering,
rather than by nucleus rotation
\citep{jewitt2025hubble,kareta2025near,hartman2026hatpi,hui2026nucleus}.
Jet position angles provide valuable projected constraints,
but they do not have the capacity to determine the full 3D pole orientation, source latitude, or
time-dependent emission history \citep{serra2025pre}.
Forward modeling of the dust coma therefore provides a
practical route to characterizing the dust activity and placing
constraints on the spin-related source geometry.

In this work, we investigate the dust activity of 3I/ATLAS by
combining high-resolution HST imaging with multi-epoch
wide-field ZTF observations. The HST image provides a detailed
view of the inner coma and the sunward dust structure, while
the ZTF sequence traces the temporal evolution of the extended
dust morphology over several weeks. We used a dust-dynamical
model to characterize the dust properties and constrain the
spin-related activity geometry. We then examined the
implications for the latitude of the sunward jet and the
seasonal evolution of the activity.

\section{Data} \label{sec:data}
We analyzed HST/WFC3 F350LP imaging of 3I/ATLAS obtained on
2025 July 21 and six epochs of ZTF $r$-band imaging between
July 26 and August 21. The HST data provide a high-resolution
view of the inner coma morphology, while the ZTF observations
provide a temporal baseline for tracking the evolution of the
extended dust morphology. In addition, we used reported
photometric measurements from the Comet Observation Database
(COBS) as an independent comparison with the brightness
evolution in the dust-dynamical modeling.
The observational circumstances and data reduction are
described in Appendix~\ref{app:data}.

\section{Model and results}
\label{sec:model_results}

We modeled the observed dust distribution under solar gravity
and radiation pressure, neglecting the nucleus gravity
\citep{liu2016dynamics,liu2025great,liu2025physical}.
After testing isotropic emission, we used the forward Monte
Carlo dust-tail code of \citet{moreno2025cometary} to explore
anisotropic emission from a rotating spherical nucleus.
The fitting was constrained jointly by the isophotal morphology
and aperture-integrated brightness.
We adopted a dust bulk density of
$\rho_{\rm d}=500~{\rm kg~m^{-3}}$,
radiation-pressure efficiency of $Q_{\rm pr}=1$,
geometric albedo of $p=0.04$, and a linear phase coefficient of
$0.026~{\rm mag~deg^{-1}}$ \citep{hui2026nucleus}.
On the sunlit surface, the adopted ejection law is
$v_{\rm ej}=50\beta^{1/2}(\cos z)^{1/2}~{\rm m~s^{-1}}$,
where $\beta$ is the ratio of solar radiation pressure to
gravity and $z$ is the solar zenith angle
\citep{jewitt2025hubble,crifo1997dependence,moreno2025dust}.
The dynamical prescription, fitting procedure, and model
comparisons are presented in Appendix~\ref{app:model}.

\subsection{Source geometry}

None of the tested isotropic models are able to reproduce both the
prominent sunward plume and the asymmetric near-nucleus
isophotes. A sunward hemispherical emission model also fails
to reproduce the HST morphology.
The best agreement with the HST--ZTF morphology was obtained
for a high-obliquity solution with activity concentrated at
high southern latitudes.
The spin orientation is specified by the obliquity, $I$, and
the argument of the subsolar meridian at perihelion, $\Phi$.
The preferred geometry is characterized by \(I\simeq85^\circ\),
\(\Phi\simeq15^\circ\), and an active latitude range between
\(-90^\circ\) and \(-45^\circ\).
A retrograde configuration with \(I\simeq95^\circ\),
corresponding to the opposite spin-pole choice and, hence,
to reversed signs of the body-fixed source latitudes,
gives a comparable fit.
For simplicity, we adopt the prograde solution hereafter.

In this configuration, the high-latitude active region remains
illuminated during the observed interval, leading to sustained
dust emission from the sunward side of the nucleus and producing
the prominent sunward plume seen in the HST image.
Solar radiation pressure then sweeps part of the released
material into the weaker antisolar component.
The preferred model captures the inner HST morphology and
the subsequent large-scale evolution traced by ZTF, although
the outermost contours are not reproduced in every detail
(Fig.~\ref{fig:ztf_sequence}).
Because the model contains several coupled parameters, the solution is not unique.

\subsection{Dust-production history and grain-size evolution}
\label{subsec:dust_history}

The modeled dust activity begins in late January 2025,
defined here as the epoch when the dust-production rate exceeds
\(1~{\rm kg~s^{-1}}\) and increases during the inbound evolution.
As shown in Figure~\ref{dustparameter}a, the modeled dust-production rate
	gradually increases to approximately
	$20\,\mathrm{kg\,s^{-1}}$, remains nearly constant
	for several tens of days, and subsequently rises to
	approximately $50\,\mathrm{kg\,s^{-1}}$
	by 2025 August 21.

The adopted grain-size distribution follows
$n(a) \propto a^{-s}$, with the minimum grain radius
fixed at $a_{\min}=1\,\mu\mathrm{m}$.
The maximum grain radius increases from approximately
1 to 5 mm, while the size-distribution index
$s$ increases from approximately 3.3 to 3.6
during the modeled interval. These indices are broadly consistent with \(\kappa\simeq-3.5\) reported by \citet{moreno2026dust},
although the corresponding particle-size ranges are not
identical.
The mean insolation averaged over the adopted southern source
gradually increases during the observed inbound interval,
owing to the combined variation of the solar-incidence
geometry and heliocentric distance.
The corresponding temporal evolution and photometric
comparison are presented in
Appendix~\ref{app:model}.

\begin{figure}
\centering
    \includegraphics[width=\columnwidth]{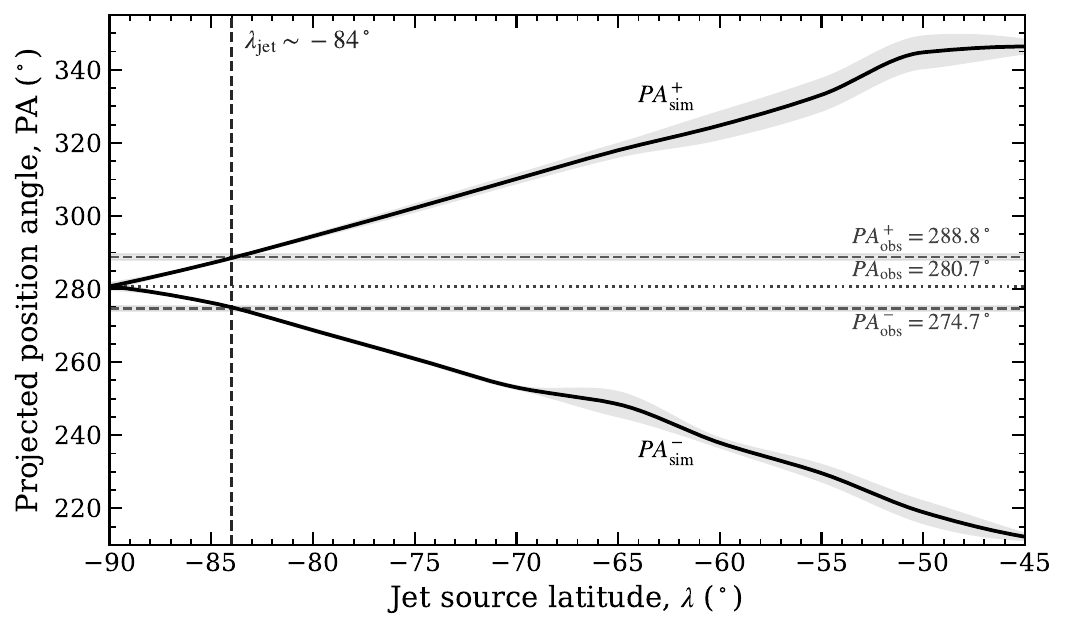}
    \caption{Projected position angle of the jet as a function of source latitude. The black solid curves show the simulated upper and lower PA boundaries, \(PA_{\rm sim}^{+}\) and \(PA_{\rm sim}^{-}\). The horizontal dashed lines mark the observed jet PA boundaries \(PA_{\rm obs}^{+}\) and \(PA_{\rm obs}^{-}\), while the horizontal dotted line marks the observed sky-projected spin-axis direction \(PA_{\rm obs}\) inferred from the mean observed jet PA, with all observational values taken from \citet{serra2025pre}. The vertical dashed line marks \(\lambda_{\rm jet}\simeq -84^\circ\), where the modeled PA envelope matches the observed PA interval between \(PA_{\rm obs}^{-}\) and \(PA_{\rm obs}^{+}\).}
    \label{jetsource}
\end{figure}

\section{Discussion} \label{sec:discussion}
\subsection{Latitude of the sunward jet} \label{sec:jet_latitude}
Recent ground-based monitoring of 3I/ATLAS reported a faint jet in the inner coma that appears aligned with the sunward plume seen in direct images \citep{serra2025pre}. The jet was detected on seven nights in 2025 August and the position angle (PA) remained close to \(\simeq280^\circ\), with a small but measurable modulation. The mean jet direction gives a sky-projected spin-axis orientation of \(PA=280.7\pm0.2^\circ\), while the observed jet spans approximately \(PA=274.7^\circ\)--\(288.8^\circ\). The HST image shows a similar fan-like feature at \(PA\simeq280^\circ\) \citep{jewitt2025hubble}. We used this observed PA interval as an additional sky-plane constraint on the dominant sunward jet.

To connect the observed PA range with the jet latitude, we assumed that the observed narrow sunward jet is the projected manifestation of the same active-source geometry used in the anisotropic model. In this model, dust is released from a prescribed latitude region on a rotating spherical nucleus and only the illuminated part of the source contributes to the dust production. For a surface element within the active region, the nominal ejection direction follows the outward local surface direction. As the nucleus rotates, this direction sweeps a conical envelope around the spin axis. The angular width of the projected PA envelope is therefore controlled mainly by the latitude difference between the dominant jet source and the rotational pole.

Using the spin-axis solution inferred from the anisotropic dust-tail model, \(I\simeq85^\circ\) and \(\Phi\simeq15^\circ\), we computed the sky-plane projection of jet cones for different source latitudes. The resulting relation between source latitude and projected PA is shown in Figure~\ref{jetsource}. The comparison accounts for both the central PA of the observed jet and the angular width of the observed PA range. A source located exactly at the south rotational pole is the limiting case. The cone collapses to the spin axis, and the projected PA stays close to the sky-projected spin-axis direction, producing a PA envelope that is too narrow to account for the measured modulation. Conversely, sources located farther from the south pole sweep wider cones and produce PA ranges that extend beyond the observed interval. The observed PA range is best reproduced by a near-polar source, with \(\lambda_{\rm jet}\simeq-84^\circ\) in the point-source approximation. This PA constraint is consistent with the active region required by the tail fitting in Section~\ref{sec:model_results}, which spans approximately \(-90^\circ\) to \(-45^\circ\) and reproduces the observed isophotes and brightness distribution. Within this active region, the projected PA of the narrow sunward jet further constrains the latitude of the collimated component.

\begin{figure*}[t]
\centering
\begin{minipage}{0.48\textwidth}
    \centering
    \includegraphics[width=\textwidth]{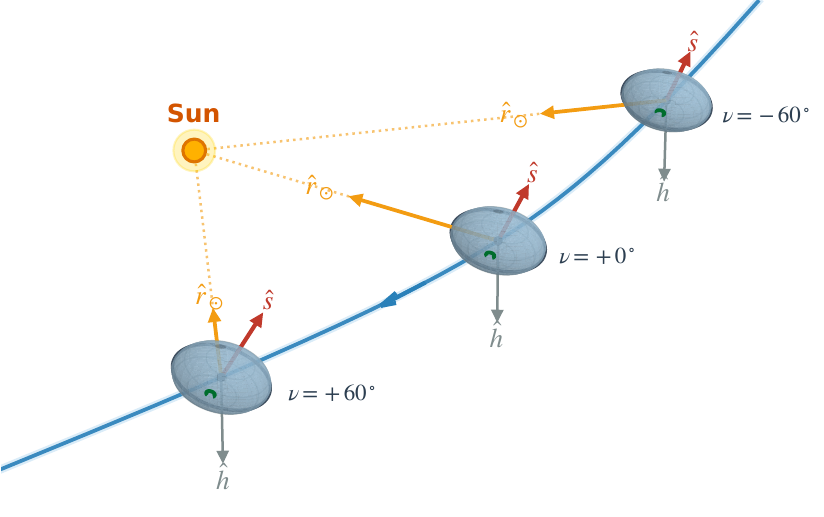}
\end{minipage}
\hfill
\begin{minipage}{0.48\textwidth}
    \centering
    \includegraphics[width=\textwidth]{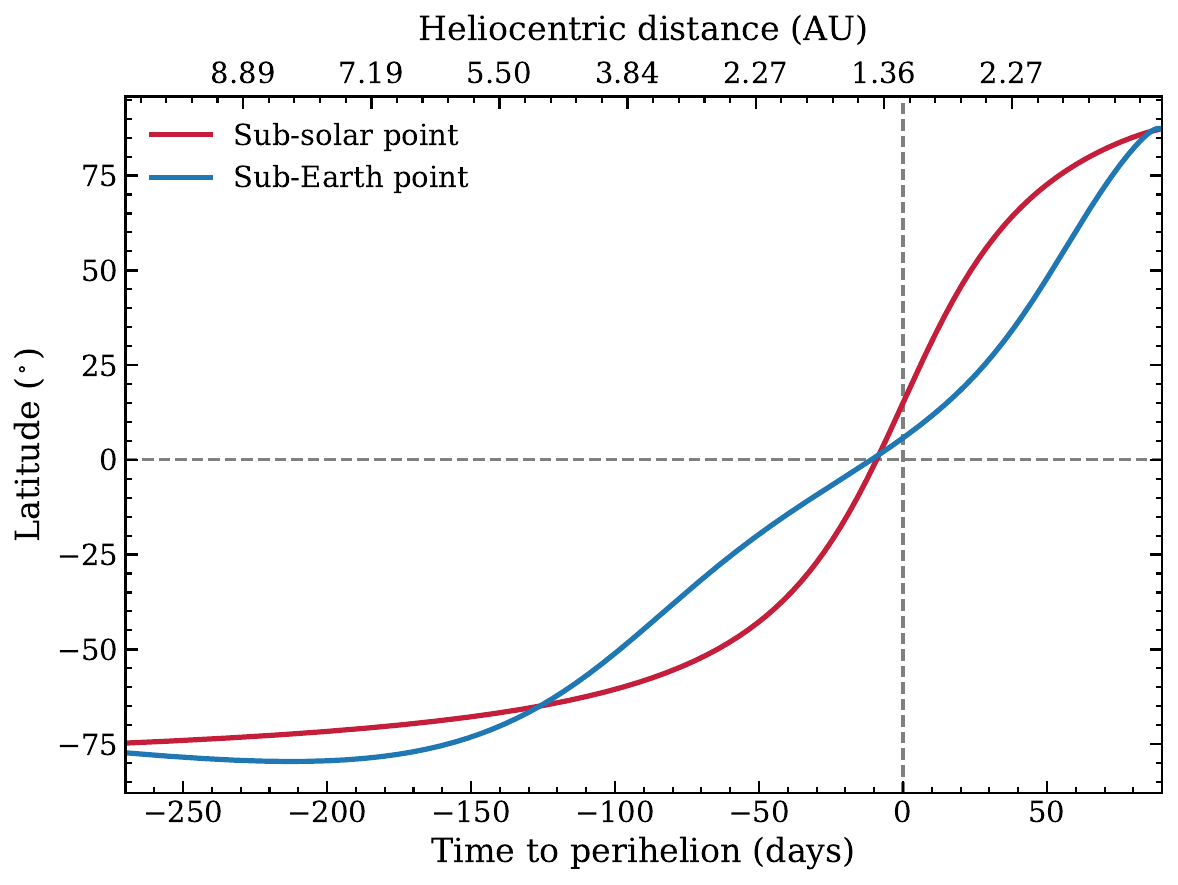}
\end{minipage}

\caption{
Seasonal illumination geometry of 3I/ATLAS corresponding to the preferred prograde configuration. Left: Schematic view of the spin axis, $\hat{s}$,
orbital angular momentum vector, $\hat{h}$, and Sun-comet direction
$\hat{r}_{\odot}$ at representative true anomalies
$\nu=-60^\circ$, $0^\circ$, and $+60^\circ$. Right: Evolution of the
subsolar and sub-Earth latitudes as a function of time from perihelion.
The migration of the subsolar latitude from southern to northern values
indicates a seasonal transition near perihelion, while the
simultaneous change in sub-Earth latitude shows that the apparent
morphology is also affected by viewing geometry.
}
\label{fig:seasonal_geometry}
\end{figure*}

\subsection{Seasonal modulation of the activity} \label{sec:seasonal}

The preferred prograde spin geometry inferred from the dust-tail modeling given in
Section~\ref{sec:model_results} implies a pronounced seasonal transition
near perihelion. As shown in Figure~\ref{fig:seasonal_geometry}, the subsolar
latitude was located in the southern hemisphere during the inbound leg,
at approximately \(-75^\circ\) at early epochs and still near
\(-50^\circ\)to \(-60^\circ\) during the month of August. It then
migrated rapidly northward across perihelion, reaching
\(\sim+15^\circ\) near perihelion and \(\gtrsim+70^\circ\) by
\(\sim50\) days after perihelion. The sub-Earth latitude evolved in the
same sense, changing from southern to northern viewing geometries.
Thus, the activity of 3I/ATLAS was not controlled only by decreasing
heliocentric distance, and the illuminated hemisphere also changed from
south to north across perihelion.

Enhanced imaging detected a faint jet on
seven nights in 2025 August, with a small periodic modulation around
the projected spin-axis direction \citep{serra2025pre}. In
Section~\ref{sec:jet_latitude}, we explain that this jet
is reproduced by emission from a near-polar southern source, with a
representative latitude of \(\lambda_{\rm jet}\simeq-84^\circ\). The subsequent morphological evolution further connects this jet source to the seasonal evolution of the illumination geometry. Tianwen-1 images obtained between 2025 September 30 and October 3 from a substantially different, out-of-orbital-plane viewing
geometry did not reveal a jet-like structure \citep{ren2026interstellar}. In contrast,
post-perihelion JWST/NIRSpec observations on 2025 December 22--23
showed species-dependent gas anisotropy, with CO displaying a projected
sunward jet-like component \citep{roth2026coma}. The pre- and post-perihelion structures likely trace different stages of the activity evolution. The pre-perihelion dust jet is associated with
the illuminated southern source identified in
our model.
After perihelion, as the subsolar latitude
migrated northward, this source would have
received progressively less direct solar illumination.
For the inferred active latitude range of
$-90^\circ$ to $-45^\circ$, the entire region
would become unilluminated once the subsolar
latitude exceeds $+45^\circ$ (Figure~\ref{fig:seasonal_geometry}).
Under the adopted insolation-dependent ejection
model, this region would then no longer
produce dust through direct solar illumination.
However, the inferred source geometry is
constrained by pre-perihelion HST and ZTF
observations and does not necessarily represent
the entire active surface of the nucleus.
The continued cometary activity observed at
post-perihelion heliocentric distances of up
to approximately 4 au may therefore involve
additional or more extended active regions,
potentially at lower or northern latitudes.
The projected-sunward CO gas anisotropy
seen by JWST may represent a later stage
in which the dominant active region had
shifted from the original southern dust source.

The morphological changes alone do not establish a seasonal origin. Projection effects, signal-to-noise
ratio, image-enhancement methods, and viewing geometry can all affect the apparent
visibility of a jet. The compositional asymmetry between inbound and outbound phases
provides a complementary diagnostic. During the inbound phase, when
the southern hemisphere was preferentially illuminated, 3I/ATLAS was
strongly carbon-chain depleted. Pre-perihelion spectra gave
\(\log[Q({\rm C}_2)/Q({\rm CN})]\lesssim -0.8\), while an independent
spectrum at \(r_{\rm H}=2.98\) au yielded
\(\log[Q({\rm C}_2)/Q({\rm CN})]=-0.86\) and
\(\log[Q({\rm C}_3)/Q({\rm CN})]=-1.47\)
\citep{salazar2025onset,lazzarin2026preperihelion}. Metal emission provides an additional constraint on the inbound state. Ni~{\sc i} was detected already at $r_{\rm H}\simeq 3.78$ au and CN at $r_{\rm H}\simeq 3.65$ au, whereas Fe~{\sc i} was not detected until substantially smaller heliocentric distances \citep{rahatgaonkar2025very,hutsemekers2026pre}. Together with the carbon-chain depletion, these measurements indicate an inbound coma that was C$_2$-poor, Ni-bright, and Fe-faint.

After perihelion, when the subsolar point had migrated to northern latitudes, the spectra indicate that C\(_2\) became less depleted, with
\(\log[Q({\rm C}_2)/Q({\rm CN})]\simeq -0.13\) in the multi-epoch
optical data. Furthermore, it showed that the outbound metal production was enhanced
relative to inbound measurements at comparable heliocentric distances
\citep{zhao2026postperihelion}. Independent post-perihelion IFU observations at
\(r_{\rm H}=1.509\) au measured
\(Q({\rm Fe})=(9.55\pm3.96)\times10^{25}\) atoms s\(^{-1}\) and
\(Q({\rm Ni})=(6.61\pm2.74)\times10^{25}\) atoms s\(^{-1}\),
corresponding to
\(\log[Q({\rm Ni})/Q({\rm Fe})]=-0.16\pm0.03\), close to the range
observed in Solar System comets \citep{hoogendam2026postperihelion}. The
post-perihelion spectra also suggest a potentially high outbound CO
abundance, \(Q({\rm CO})/Q({\rm H_2O})\gtrsim7.5\) at
\(r_{\rm H}\sim1.9\) au, if the residual [O~{\sc i}] emission is
attributed to CO \citep{zhao2026postperihelion}. Because these differences involve
relative abundances, not only absolute production rates, they suggest
that different material or different volatile reservoirs contributed to
the coma after perihelion.

Seasonal illumination may also connect the
pre-perihelion dust jet and its later weakening
with the post-perihelion gas anisotropy and
changes in coma composition.
If the nucleus is compositionally heterogeneous,
the shift in dominant active regions could
alter the relative contributions of different
volatile reservoirs to the coma.
This interpretation is not unique, because
species-dependent outflow, projection effects,
changing viewing geometry, and intrinsic
source heterogeneity may also contribute
to the observed pre- and post-perihelion
differences.

\section{Conclusions}
\label{sec:conclusions}

In this work, we combined high-resolution HST imaging with multi-epoch ZTF observations and dust-dynamical modeling to investigate the anisotropic dust activity of 3I/ATLAS. Our main conclusions are as follows:

\begin{enumerate}
    \item The tested isotropic emission models do not reproduce the observed dust morphology. The sunward dust structure and its temporal evolution are better explained by anisotropic dust emission from a rotating nucleus. Under the adopted prograde interpretation, the preferred solution has a high-obliquity spin state with \(I\simeq85^\circ\) and \(\Phi\simeq15^\circ\). 
    
    \item The morphology favors dust emission from a high-southern-latitude source region spanning approximately \(-90^\circ\) to \(-45^\circ\). The reported jet PA modulation provides an additional observational constraint and is consistent with a near-polar collimated component at \(\lambda_{\rm jet}\simeq-84^\circ\).

    \item The preferred model is consistent with sustained dust activity beginning in late January 2025, with $v_{\mathrm{ej}} = 50\beta^{1/2}(\cos z)^{1/2}\, \mathrm{m\,s^{-1}}$. The modeled dust-production rate increases from
    	approximately $20\,\mathrm{kg\,s^{-1}}$
    	on 2025 July 21 to about
    	$50\,\mathrm{kg\,s^{-1}}$
    	by 2025 August 21.
    With $a_{\min}=1\,\mu\mathrm{m}$ fixed,
    the maximum grain radius increases from
    approximately 1 to 5 mm, while the
    size-distribution index $s$ increases from
    approximately 3.3 to 3.6. 
    
    \item The inferred spin geometry predicts a seasonal transition across perihelion. The high-southern-latitude source is preferentially illuminated during the inbound phase, consistent with the observed pre-perihelion sunward jet-like structure. As the subsolar latitude migrates northward across perihelion, the illumination of the southern source decreases. This seasonal evolution provides a possible explanation for the pre-perihelion jet and its subsequent weakening.
    \end{enumerate}
    
Overall, our results suggest that localized anisotropic
dust emission and seasonal illumination changes
jointly contribute to the observed dust morphology
and its evolution.

\begin{acknowledgements}
The work was supported by the Science and Technology Development Fund (FDCT) of Macau (grant Nos. 0008/2024/AKP, 0034/2024/AMJ, 0008/2024/ITP1, 002/2024/SKL, 0002/2025/AKP), the National Key Research and Development Program of China (grant No.~2024YFE0201000), and the National Natural Science Foundation of China (No.~12472048). We thank Fernando Moreno for making the COMTAILS dust-tail
simulation code publicly available.
\end{acknowledgements}

\bibliographystyle{aa}
\bibliography{references}

\begin{appendix}
\nolinenumbers
\section{Observations and data reduction}
\label{app:data}

The observational geometries of the HST and ZTF data are
summarized in Table~\ref{tab:observing_geometry}.
\begin{table*}
	\centering
	\caption{Observing geometry.}
	\label{tab:observing_geometry}
	
	\begin{minipage}{\textwidth}
		\centering
		\setlength{\tabcolsep}{12pt}
		
		\begin{tabular}{lcccccccc}
			\hline
			\hline
			\noalign{\smallskip}
			UT date & $(t-T_{\rm p})^{\rm a}$ & $r_{\rm H}^{\rm b}$
			& $\Delta^{\rm c}$ & $\alpha^{\rm d}$
			& $\theta_{-\odot}^{\rm e}$ & $\theta_{-V}^{\rm f}$
			& $\delta^{\rm g}$ & Facility \\
			\noalign{\smallskip}
			\hline
			\noalign{\smallskip}
			2025 Jul 21 & $-100$ & 3.852 & 2.997 & 9.3
			& 100.3 & 97.3 & $-0.7$ & HST \\
			2025 Jul 26 & $-95$ & 3.688 & 2.905 & 11.3
			& 100.1 & 98.1 & $-0.6$ & ZTF \\
			2025 Jul 31 & $-90$ & 3.524 & 2.826 & 13.4
			& 100.2 & 98.9 & $-0.4$ & ZTF \\
			2025 Aug 9 & $-81$ & 3.233 & 2.715 & 16.9
			& 100.8 & 100.4 & $-0.2$ & ZTF \\
			2025 Aug 11 & $-79$ & 3.169 & 2.696 & 17.6
			& 101.0 & 100.7 & $-0.1$ & ZTF \\
			2025 Aug 13 & $-77$ & 3.106 & 2.678 & 18.3
			& 101.2 & 101.0 & $-0.1$ & ZTF \\
			2025 Aug 21 & $-69$ & 2.853 & 2.622 & 20.8
			& 102.0 & 102.3 & $0.2$ & ZTF \\
			\noalign{\smallskip}
			\hline
		\end{tabular}
		
		\vspace{0.2cm}
		\raggedright
		\small
		\textbf{Notes.}\\
		$^{\rm a}$ Time relative to perihelion
		($T_{\rm p} =$ UT 2025 October 29), in days.\\
		$^{\rm b}$ Heliocentric distance, in au.\\
		$^{\rm c}$ Observer--comet distance, in au.\\
		$^{\rm d}$ Phase angle, in degrees.\\
		$^{\rm e}$ Position angle of the projected antisolar direction,
		measured eastward from north.\\
		$^{\rm f}$ Position angle of the projected negative heliocentric
		velocity vector, measured eastward from north.\\
		$^{\rm g}$ Observer latitude with respect to the comet's orbital
		plane, in degrees.
		
	\end{minipage}
\end{table*}

\subsection{Hubble Space Telescope}
\label{hst}
3I/ATLAS was observed with HST on 21 July 2025 under
target-of-opportunity program GO 17830 (PI: David Jewitt).
The data were acquired with the Wide Field Camera 3 (WFC3)
using the broad F350LP filter, whose effective central
wavelength and bandpass width are approximately
5874~\AA\ and 4800~\AA, respectively.
The available data consist of four exposures, including two
40~s frames and two 25~s frames, corresponding to a total
exposure time of 130~s.
We retrieved the standard pipeline-calibrated data products
from the Mikulski Archive for Space Telescopes (MAST).
Individual frames were aligned on the comet photocenter and
combined after rejecting cosmic rays and background sources.
For the morphological analysis, we extracted a
$6\arcsec \times 6\arcsec$ cutout centered on the comet from
the combined image.
The image has a pixel scale of $0\farcs04$ pixel$^{-1}$.

\subsection{Zwicky Transient Facility}
\label{ztf}

We used archival survey images of 3I/ATLAS obtained by the
Zwicky Transient Facility (ZTF) on the Palomar 48-inch Samuel
Oschin Telescope. The data were retrieved from the NASA/IPAC
Infrared Science Archive (IRSA) as
$500\arcsec \times 500\arcsec$ cutout products centered on the
predicted position of the comet.
The selected ZTF data span UT 2025 July 26 to August 21,
providing multi-epoch $r$-band imaging after the HST observation.
Each exposure has an integration time of 30~s, and the images
have a pixel scale of $1\farcs012$ pixel$^{-1}$.
For each exposure, the image quality and observing conditions
were obtained from the corresponding ZTF image headers.
The selected images have seeing FWHM values in the range
$1\farcs7$--$2\farcs3$ and were obtained at airmasses between
1.8 and 2.2.
Images affected by poor seeing, high background, severe
trailing, or contamination from nearby field sources were
excluded from the analysis.
For the image analysis, each downloaded IRSA cutout was further
cropped to a $40\arcsec \times 40\arcsec$ region centered on
the comet.

\section{Dust-dynamical modeling and morphological assessment}
\label{app:model}

\begin{figure*}[t]
	\sidecaption
	\includegraphics[width=12cm]
	{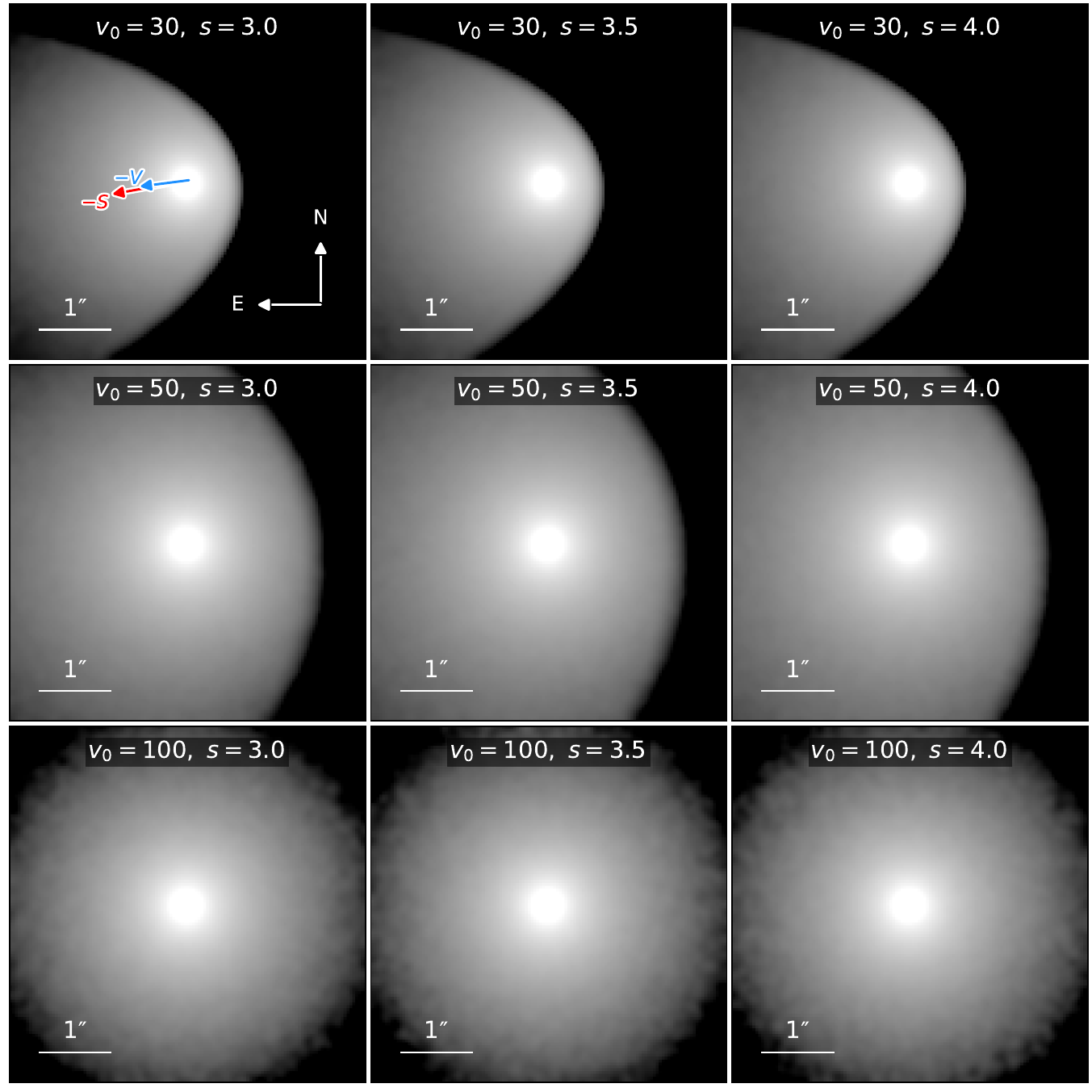}
	\caption{
		Representative isotropic simulations for the HST observation on 2025 July 21.
		Rows correspond to \(v_0=30,50,\) and
		\(100~{\rm m~s^{-1}}\) in the ejection law
		\(v_{\rm ej}=v_0\beta^{1/2}\), and columns correspond
		to size-distribution indices \(s=3.0,3.5,\) and \(4.0\).
		All panels assume uniform dust emission over \(4\pi\) sr
		and are displayed with the same asinh stretch.
		The red and blue arrows in the upper-left panel indicate
		the projected antisolar direction \((-S)\) and negative
		heliocentric-velocity direction \((-V)\), respectively,
		and apply to all panels.
		The white compass indicates north and east.
	}
    \label{fig:appendix_figure}
\end{figure*}

\begin{figure*}[!tp]
	\sidecaption
	\includegraphics[page=1,width=12cm]{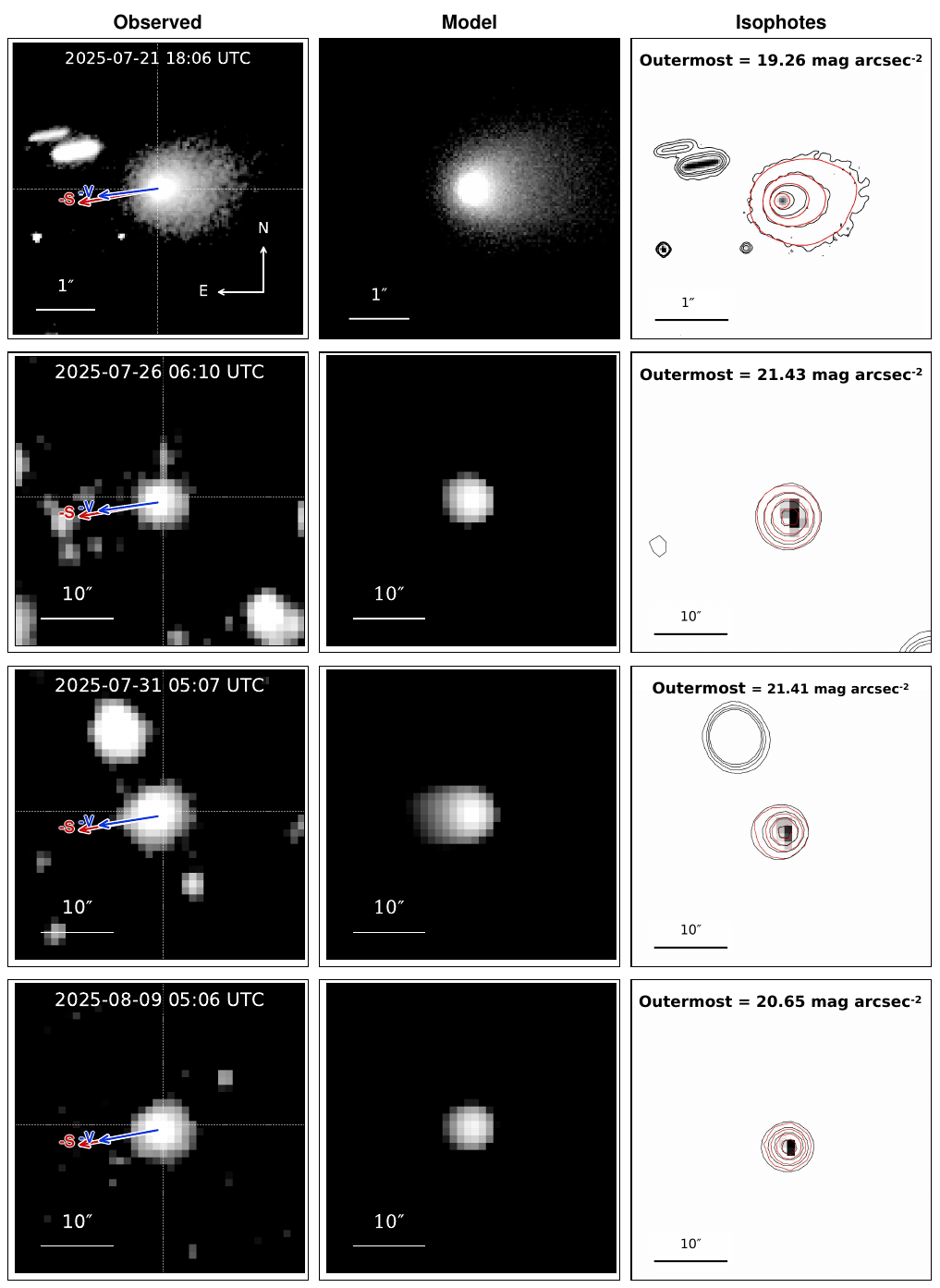}
	\caption{
		Observed and modeled dust morphology of 3I/ATLAS at seven epochs.
		Each row corresponds to one observing epoch.
		From left to right, the columns show the observed image,
		the synthetic image from the anisotropic dust model,
		and the comparison between observed and modeled isophotal contours.
		This page shows the HST observation on 2025 July 21 and the ZTF epochs
		of July 26, July 31, and August 9; the remaining three ZTF epochs
		are shown on the following page.
		Black and red contours denote the observed and modeled isophotes,
		respectively.
		The labeled value gives the surface brightness of the outermost contour.
		All ZTF panels share the same angular scale.
		The arrows labeled $-S$ and $-V$ indicate the antisolar and negative
		heliocentric velocity directions, respectively.
	}
	\label{fig:ztf_sequence}
\end{figure*}

\begin{figure*}[!tp]
	\addtocounter{figure}{-1}
	\ifdefined\theHfigure
	\renewcommand{\theHfigure}{\thefigure.continued}
	\fi
	\sidecaption
	\includegraphics[page=2,width=12cm]{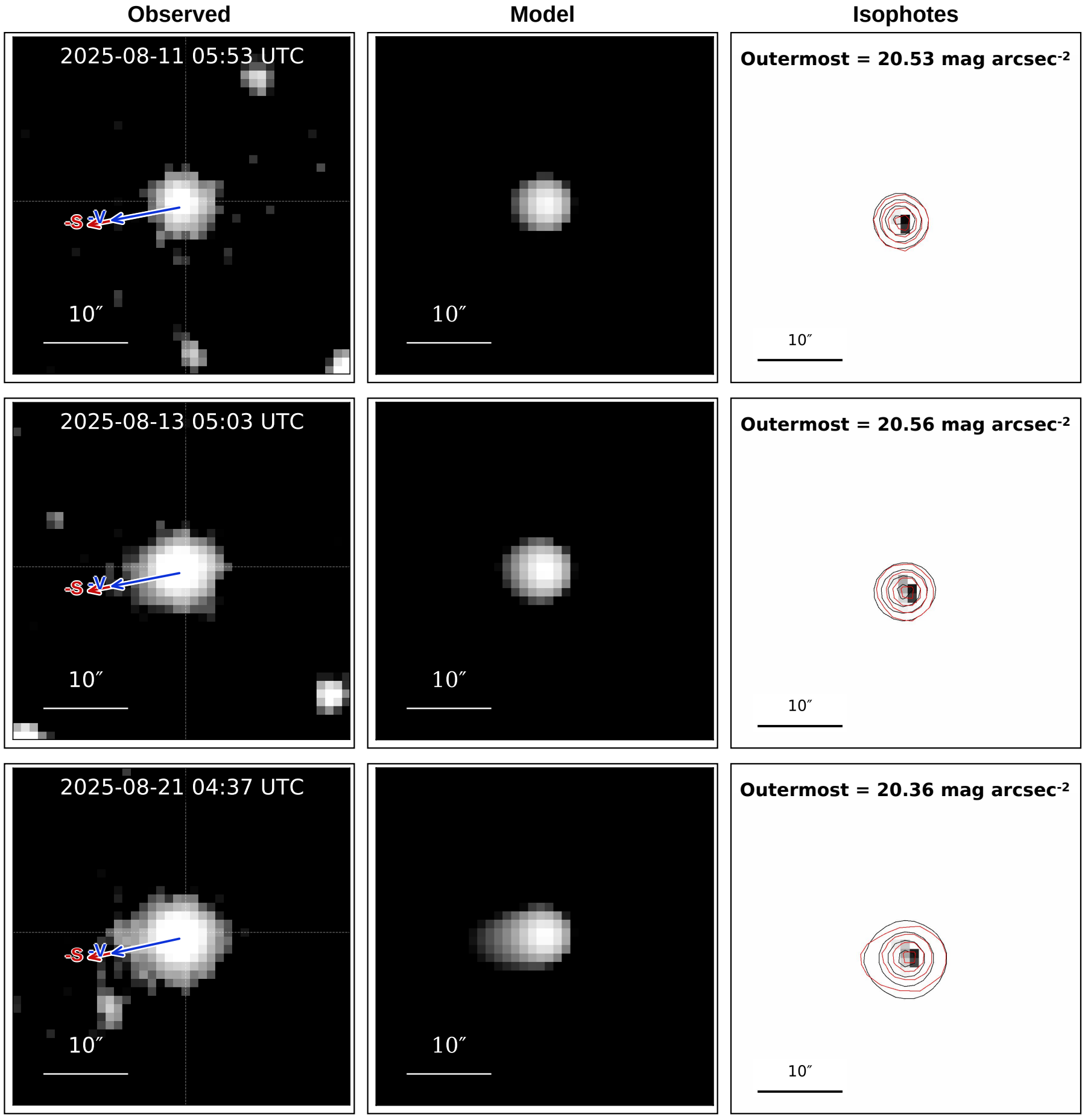}
	\caption[]{
		Continued. ZTF observations and model comparisons for
		2025 August 11, 13, and 21.
		The column order, contour colors, angular scale, and
		arrow definitions are the same as on the preceding page.
	}
	\label{fig:ztf_sequence_continued}
\end{figure*}
\subsection{Dust-dynamical framework}

We modeled the observed dust distribution of 3I/ATLAS using
a dust-dynamics simulation procedure based on
\citet{liu2016dynamics,liu2025great,liu2025physical}.
This procedure computes the trajectories of dust particles
and converts their projected positions into synthetic images.
After release from the nucleus, dust particles were assumed
to be governed mainly by solar gravity and solar radiation
pressure, while the gravity of the nucleus was neglected.
In a heliocentric inertial frame, the equation of motion is
written as
\begin{equation}
\frac{d^2\boldsymbol{r}}{dt^2}
=
-\frac{GM_\odot(1-\beta)}{r^3}\boldsymbol{r},
\label{eq:eom}
\end{equation}
where $\boldsymbol{r}$ is the heliocentric position vector
of a dust particle, and $\beta$ is the ratio of solar
radiation pressure to solar gravity.
For spherical grains, we use
$\beta=C_{\rm pr}Q_{\rm pr}/(2\rho_{\rm d}a)$,
with $C_{\rm pr}=1.19\times10^{-3}~{\rm kg~m^{-2}}$,
$Q_{\rm pr}=1$, $\rho_{\rm d}=500~{\rm kg~m^{-3}}$,
and particle radius $a$.
In the simulation, dust particles are released from the comet
at a given ejection time and are numerically propagated to the
observing epoch.
The resulting three-dimensional particle positions are then
transformed to the observer's sky plane and binned onto an
image grid matching the pixel scale of the observations.
The modeled image is finally convolved with a Gaussian kernel
comparable to the seeing of the corresponding exposure,
allowing direct comparison with the observed dust morphology.

\subsection{Isotropic simulations}
\label{isotropic}

Before running the simulations, the main input parameters
were constrained using the available observational and
physical information.
These parameters include the activity interval, the ejection
velocity law, the particle-size range, and the size-distribution
index.
The activity onset time was allowed to precede the first HST
observation and was guided by prediscovery photometric
constraints from ZTF and TESS, which indicate that 3I/ATLAS
was already active at large heliocentric distances, possibly
near \(r_{\rm H}\sim9~{\rm au}\)
\citep{ye2025prediscovery}.
We used 1 March 2025 only as an initial trial date.
The pre-observation activity history was subsequently adjusted
as part of the iterative forward modeling.

The ejection speed was parameterized as
$v_{\rm ej}=v_0\beta^{1/2}$.
Following the HST analysis of \citet{jewitt2025hubble},
we adopted $v_0=50~{\rm m~s^{-1}}$, corresponding to
$v_{\rm ej}=50\beta^{1/2}~{\rm m~s^{-1}}$.
The dust grains were assumed to follow a differential
power-law size distribution,
$n(a)\,{\rm d}a\propto a^{-s}\,{\rm d}a$,
between $a_{\rm min}$ and $a_{\rm max}$.
For the preliminary test, we fixed
$a_{\rm min}=1~\mu{\rm m}$, $a_{\rm max}=1~{\rm mm}$,
and $s=3.5$.
With these nominal parameters, we tested an isotropic emission
model against the HST morphology.
Dust particles were ejected uniformly over $4\pi$ steradians
and propagated to the HST observation on 2025 July 21.

We then explored a grid of isotropic models by varying the
activity onset time, velocity scale, particle-size range,
and size-distribution index.
Representative examples are shown in
Figure~\ref{fig:appendix_figure}.
Across the explored isotropic parameter space, changes in
these parameters mainly modify the radial extent, width,
and relative brightness of the modeled dust distribution.
None of the tested isotropic cases reproduces both the
prominent sunward plume and the asymmetric near-nucleus
isophotes seen in the HST image.
The isotropic models can produce a broad
radiation-pressure-swept antisolar component, but they do not
account for the observed one-sided sunward structure.
We therefore conclude that the HST morphology is not adequately
described by an isotropic source alone.

\subsection{Anisotropic Monte Carlo modeling}

Following the failure of the isotropic test, we used the
publicly available forward Monte Carlo dust-tail code
developed by \citet{moreno2025cometary} to explore anisotropic
emission geometries.
In this framework, synthetic dust images are generated by
sampling particles released from the comet, propagating them
under solar gravity and radiation pressure, and projecting
their positions onto the observer's sky plane.
Anisotropy is introduced by prescribing a non-uniform source
distribution on a rotating spherical nucleus.
In practice, the emission can be restricted to the sunward
hemisphere or to a localized active region defined by its
latitude range.
The spin orientation of the nucleus is specified by the
obliquity \(I\) and the argument of the subsolar meridian
at perihelion \(\Phi\).

We used the code to generate synthetic images to fit the
HST and ZTF data.
The model fitting was constrained by two observational
quantities.
The first is the isophotal morphology, including the direction
and curvature of the sunward plume, the asymmetric near-nucleus
contours in the HST image, and the large-scale dust distribution
in the ZTF sequence.
The second is the aperture-integrated brightness, measured
from both the observed and synthetic images using the same
apertures.
The isophotal constraint is primarily sensitive to the emission
geometry, the ejection direction, the velocity field, and the
particle-size distribution.
The integrated brightness mainly constrains the total amount
of dust contributing to the scattered light, and therefore
the dust-production normalization.
These two constraints are not fully independent, because
changes in particle size, velocity, and activity history can
affect both the morphology and the total brightness.

\begin{figure}
	\centering
	\includegraphics[width=0.49\textwidth]
	{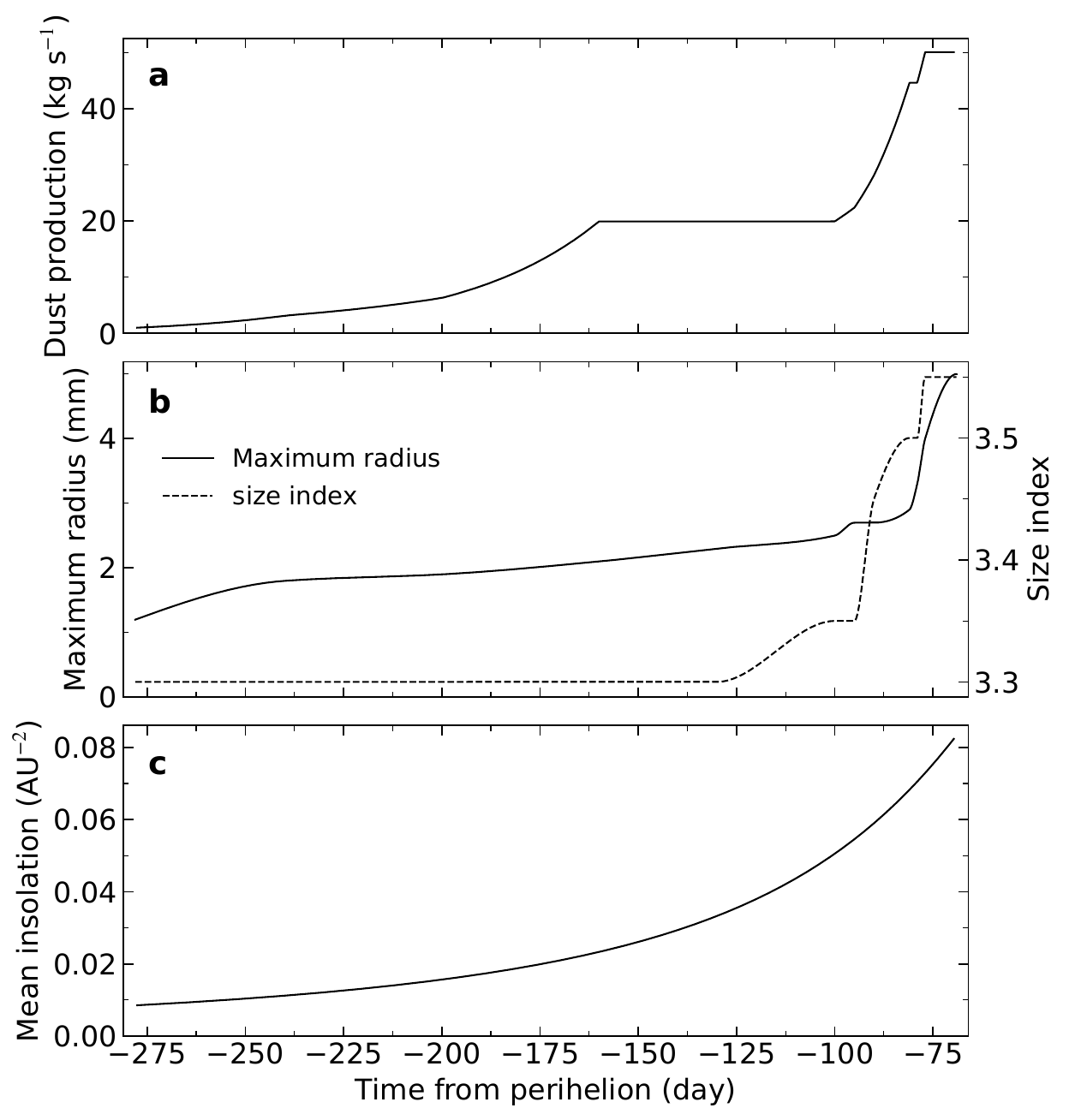}
	\caption{
		Physical evolution of the preferred anisotropic
		dust model. The panels show
		(a) the dust-production rate,
		(b) the maximum grain radius (solid line)
		and the power-law size-distribution index
		(dashed line), and
		(c) the mean insolation averaged over the adopted
		southern source latitude range.
		Negative times indicate epochs before perihelion.
	}
	\label{dustparameter}
\end{figure}

To reduce the degeneracy of the model, several parameters were
fixed or restricted before the anisotropic search.
We adopted a dust bulk density of
$\rho_{\rm d}=500~{\rm kg~m^{-3}}$,
radiation-pressure efficiency $Q_{\rm pr}=1$,
and geometric albedo $p=0.04$. The minimum grain radius was fixed at
	$a_{\min}=1\,\mu\mathrm{m}$ throughout the modeled interval,
	following previous Monte Carlo dust-tail modeling of
	2I/Borisov \citep{de2020visible}.
	This choice is also consistent with the adopted approximation
	$Q_{\rm pr}\simeq1$ for absorbing spherical grains of
	micrometer size and larger \citep{pozuelos2015dust}. The phase-angle correction was applied using the linear phase
coefficient of $0.026~{\rm mag~deg^{-1}}$ measured by
\citet{hui2026nucleus}.
Following \citet{jewitt2025hubble}, we adopted
$50\beta^{1/2}~{\rm m~s^{-1}}$ as the sunward ejection speed.
In the anisotropic model, this speed was modified by the
solar-zenith-angle dependence $v\propto(\cos z)^{1/2}$
suggested by hydrodynamical dust-coma calculations
\citep{crifo1997dependence,moreno2025dust}, giving
$v_{\rm ej}=50\beta^{1/2}(\cos z)^{1/2}~{\rm m~s^{-1}}$
on the sunlit surface, where $z$ is the solar zenith angle
at the emission point.
The remaining adjustable parameters were the source geometry,
including the spin-axis orientation and active latitude range,
the time dependence of the dust-production rate, and the
dust-size distribution.
In the fitting process, the source geometry was mainly
constrained by the observed isophotal morphology, whereas
the dust-production rate was adjusted to match the
aperture-integrated brightness.

We fitted the images iteratively.
We first searched for a model that reproduced the HST image,
because this observation provides the strongest constraint
on the near-nucleus morphology and therefore on the source
geometry.
Within this procedure, we explored source geometries by
varying the obliquity $I$, the argument of the subsolar
meridian at perihelion \(\Phi\), and active-source latitude.
Once a satisfactory source geometry was obtained from the
HST fit, we kept it fixed as much as possible when modeling
the ZTF sequence.
This geometry was then used as the starting point for the
first ZTF observation on 2025 July 26 and subsequently propagated to the later
ZTF images.
Whenever possible, only the time-dependent dust parameters,
such as the production normalization, particle-size distribution,
and activity history between adjacent epochs, were adjusted.
In practice, acceptable fits to later images sometimes
required us to revisit earlier choices of the activity history,
and the sequence was repeated until a consistent fit to the
full HST--ZTF image set was obtained.
The preferred model is defined as the solution that provides
a reasonable simultaneous match to the observed isophotal
structure and the aperture-integrated brightness over all epochs.
\begin{figure}
	\centering
	\includegraphics[width=0.49\textwidth]
	{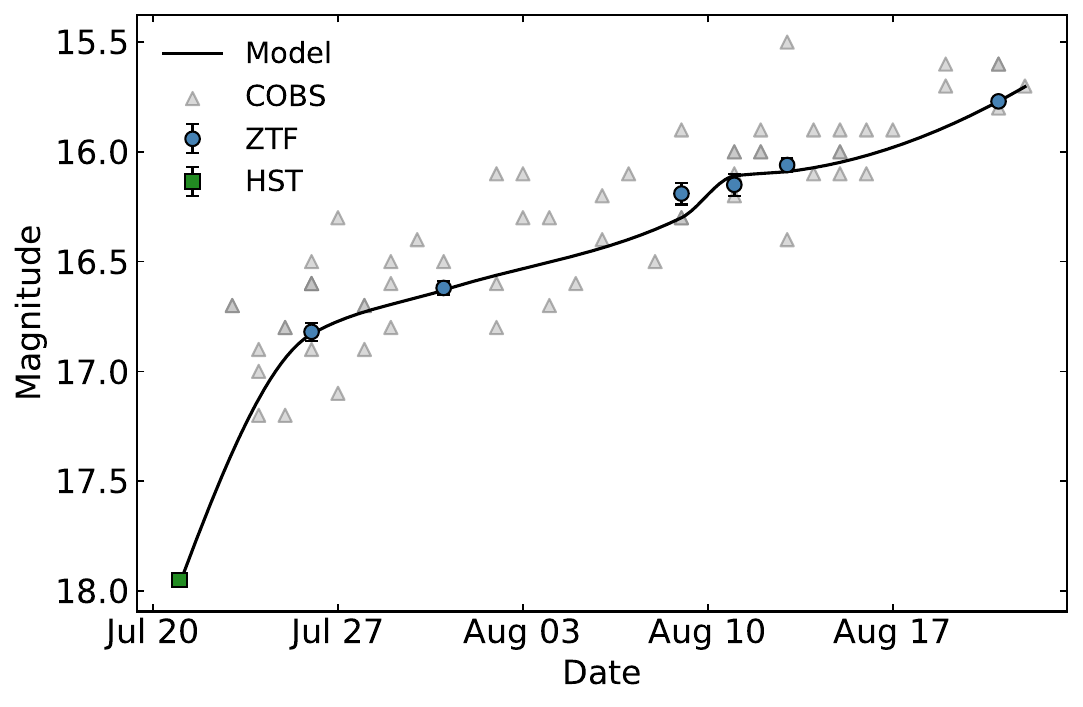}
	\caption{
		Pre-perihelion light curve of 3I/ATLAS compared with the
		preferred model.
		The black curve shows the model brightness, blue circles
		and the green square denote the ZTF and HST photometry,
		respectively, and gray triangles show COBS measurements
		for comparison.
	}
	\label{light_curve_fitting_chronological}
\end{figure}

\subsection{Morphological assessment}

Figure~\ref{fig:ztf_sequence} shows the HST image and the
subsequent ZTF $r$-band image sequence of 3I/ATLAS.
The HST image reveals a compact inner coma and a broad
asymmetric dust plume extending sunward, together with a much
weaker tail swept in the antisolar direction.
Compared with the HST image, the seeing-limited ZTF images
have much lower spatial resolution, and therefore fine
near-nucleus structures cannot be distinguished.
Nevertheless, since all ZTF panels are displayed on the same
angular scale, the sequence shows that the near-nucleus dust
coma becomes progressively more extended with time, and that
the low-surface-brightness dust feature becomes increasingly
apparent.

We first tested a sunward hemispherical emission model.
Although this model introduces a preferred sunward direction,
the resulting synthetic image remains qualitatively similar
to the isotropic case.
The near-nucleus coma is still symmetric, and the dominant
tail-like structure is a narrow antisolar feature produced
by radiation pressure.
This morphology does not match the HST image, which shows
a prominent sunward plume and asymmetric near-nucleus isophotes.
We therefore reduced the extent of the active region and
varied the spin-axis orientation and active latitude range.
The preferred source geometry is reported in
Section~\ref{sec:model_results}.

Figure~\ref{fig:ztf_sequence} compares the observed and synthetic
isophotal morphology for the HST and ZTF epochs.
For the HST observation on 2025 July 21, the model reproduces the asymmetric
near-nucleus contours and the direction of the sunward plume.
The agreement is best for the inner HST isophotes, whereas
the outermost contours are not reproduced in every detail.
In particular, the observed plume has a more irregular
boundary than the synthetic image, suggesting that the real
source distribution may be more complex than a single active
region on a spherical nucleus.
For the ZTF epochs, the lower spatial resolution prevents
a detailed test of the inner-coma structure.
Nevertheless, the model gives a reasonable match to the
overall extent and orientation of the low-surface-brightness
dust coma on the same angular scale.
Some differences in the outermost contours are expected
because the ZTF images are seeing limited and affected by
background sources, sky subtraction uncertainties, and
PSF convolution.
Additional discrepancies may also reflect simplifications
in the adopted source geometry, velocity law, and particle-size
distribution.

\subsection{Dust-production and grain-size evolution}
The physical evolution associated with the preferred
	anisotropic model is summarized in Figure~\ref{dustparameter}. Figure~\ref{dustparameter}a shows the temporal evolution of the modeled
	dust-production rate.
	The rate initially increases gradually, reaching
	approximately $20\,\mathrm{kg\,s^{-1}}$ at about
	160 days before perihelion.
	It then remains nearly constant at this level
	until approximately 100 days before perihelion,
	followed by a more rapid increase to about
	$50\,\mathrm{kg\,s^{-1}}$ toward 2025 August 21.

	 Figure~\ref{dustparameter}b presents the temporal evolution of the	maximum grain radius and the power-law
	size-distribution index. The maximum grain radius increases gradually during
	the early modeled interval and more rapidly toward
	later epochs, while the size-distribution index
	remains near 3.3 over much of the early interval
	before increasing to approximately 3.6.

Figure~\ref{dustparameter}c shows the mean insolation averaged
over the adopted southern source latitude range, calculated
from the inferred spin geometry.
The quantity includes both the local solar-incidence geometry
and the heliocentric-distance dependence of the incident
solar flux.
The mean insolation increases gradually during the observed inbound interval.

\subsection{Photometric comparison}

Using the derived source geometry and dust-environment
parameters, we computed the aperture-integrated apparent
magnitude of the comet.
The resulting model light curve is shown as the solid line
in Figure~\ref{light_curve_fitting_chronological}.
The model agrees well with the aperture photometry measured from the HST and ZTF images.
We also compared the model with the independent COBS
measurements.
The COBS data show a larger scatter than the HST and ZTF
photometry, which is expected because they are compiled
from heterogeneous amateur observations obtained with
different instruments, filters, observing conditions,
and photometric apertures.
Nevertheless, the model follows the overall brightening
trend defined by the COBS data.
\end{appendix}

\end{document}